\documentclass{ifacconf}

\usepackage{graphicx}
\usepackage{amsmath,amssymb,amsfonts}
\usepackage{xcolor}
\usepackage[normalem]{ulem}
\usepackage[compatibility=false]{caption}
\usepackage{subcaption}   
\usepackage{afterpage}
\usepackage{natbib}
\usepackage{float}

\begin{document}

\begin{frontmatter}

{\color{red}\bfseries\boldmath
Accepted for publication as a Research Paper in the ASME Journal of Dynamic Systems, Measurement, and Control. This is the accepted manuscript version.
\par}

\title{Economic Nonlinear Model Predictive Control for Vertical-Axis Wind Turbines Across Full Wind Speed Envelope} 

%\thanks[footnoteinfo]{}

% \author[First]{Tri Ngo} 
% \author[Second]{Dan Bouzolin}
% \author[Third]{Todd Griffith}
% \author[Fourth]{Mario Rotea}

\author{
Tri Ngo,
Dan Bouzolin,
D.~Todd Griffith,
Mario A. Rotea$^*$
}

\address{
Center for Wind Energy, Mechanical Engineering Department,\\
The University of Texas at Dallas, Richardson, TX 75080, USA\\
}
%\thanks[footnoteinfo]{Corresponding author}
\thanks{$^*$Corresponding author: rotea@utdallas.edu}

\begin{abstract}                % Abstract of 50--100 words
This paper presents an Economic Nonlinear Model Predictive Control (ENMPC) framework to maximize the energy production of vertical-axis wind turbines (VAWTs).
%over a moving horizon corresponding to one rotor revolution. 
The formulation explicitly accounts for power losses and enforces constraints on rotor speed, thrust force, side-to-side force, and overturning moment. Unlike conventional controllers that rely on switching logic as a function of wind speed, the proposed ENMPC achieves seamless operation throughout the wind speed envelope using a single, unified formulation with generator-torque-only actuation.
Control performance is evaluated within the {high-fidelity Offshore Wind/Water ENergy Simulator (OWENS), with fully coupled aerodynamic and structural degrees of freedom enabled. OWENS uses the cOnvecting LAgrangian Filaments (OLAF) aerodynamics model.} The results demonstrate consistent power maximization and robust constraint satisfaction, within acceptable tolerances, across a wide range of wind conditions with turbulence intensities prescribed according to {International Electrotechnical Commission (IEC)} standards. 
\end{abstract}

\begin{keyword}
vertical-axis wind turbines, power maximization, economic nonlinear MPC 
\end{keyword}

\end{frontmatter}
%===============================================================================

\section{Introduction}
Wind energy continues to expand rapidly as a cornerstone of the transition to decarbonized electricity systems. The accelerating digitalization of the global economy—driven by the proliferation of artificial intelligence and hyper-scale data centers—is generating an unprecedented and rapidly growing demand for reliable power. By 2026, data centers are projected to consume an additional 160 to 590 TWh annually relative to 2022 levels, representing a substantial and increasing share of global electricity demand \citep{iea2024datacentres}. In this context, offshore wind is a pivotal technology, offering abundant, high-capacity-factor resources located near coastal metropolitan regions where data center demand could be required.

%VAWTs have attracted growing research interest as a promising technology for offshore and distributed wind energy applications. 
Unlike horizontal-axis wind turbines (HAWTs), VAWTs operate omnidirectionally without requiring yaw realignment, possess a lower center of gravity that simplifies floating substructure design, and permit placement of the drivetrain and generator at or near the platform deck—a critical advantage for offshore maintenance access and structural loading. Additionally, emerging evidence suggests that closely-spaced VAWT arrays can achieve higher energy densities than equivalent HAWT installations by exploiting vertical momentum exchange and favorable wake interactions \citep{dabiri2011potential}. These characteristics position VAWTs as a potentially transformative technology for next-generation offshore wind farms. 
Despite these benefits, VAWTs face significant control challenges arising from their unique aerodynamic characteristics, including periodic torque production (torque ripple), complex dynamic stall phenomena, and cyclic structural loads that vary with blade azimuthal position \citep{paraschivoiu2002wind}.

Conventional wind turbine control strategies typically employ regime-based approaches, switching between distinct controllers optimized for different operational regions: maximum power point tracking (MPPT) in below-rated wind conditions (Region 2) and power regulation through pitch or torque control in above-rated conditions (Region 3) \citep{kumar2016review,wright2004modern}. While effective for HAWTs, these methods present limitations when applied to VAWTs. %First, the switching between controllers can induce transient loads and power fluctuations at regime boundaries. 
For example, conventional approaches may not simultaneously optimize power production while enforcing multiple operational constraints such as limiting rotor speed, thrust forces, lateral forces, and overturning moments, which are critical for structural integrity and safe operation in floating offshore applications.

Model Predictive Control (MPC) has emerged as a powerful framework for wind turbine control due to its inherent ability to handle system constraints, optimize over finite prediction horizons, and accommodate complex system dynamics \citep{schlipf2013nonlinear,spencer2013model,soliman2011multiple}. Economic MPC (EMPC), a variant where the objective function directly represents economic performance rather than setpoint tracking, is particularly well-suited to wind energy applications where energy maximization is the primary goal \citep{angeli2011average,ellis2014tutorial,gros2013economic}. Recent studies have demonstrated the potential of EMPC for wind turbine applications, including power gradient management to limit the maximum rate of change of power fluctuations injected by the wind power plants to the grid \citep{hovgaard2013mpc}, load mitigation using LIDAR-based wind preview \citep{schlipf2013nonlinear}, and nonlinear control of floating platforms \citep{raach2014nonlinear}. 

The application of MPC to wind turbine control has been studied for HAWTs. \cite{schlipf2013nonlinear} demonstrated nonlinear MPC with LIDAR-based wind preview for load reduction, reducing tower and blade fatigue while enforcing pitch-rate constraints. %during extreme gusts. 
\cite{soliman2011multiple} proposed a linear multiple-model MPC to address varying dynamics across operating regimes. The operating envelope is partitioned into subregions, each represented by a locally linearized model with a corresponding MPC controller. \cite{spencer2013model} incorporated short-term wind predictions into MPC for joint power and load optimization, while \cite{jain2015design} provided systematic design and tuning guidelines for linear MPC. \cite{koerber2013combined} developed a state-constrained MPC combining feedback and feedforward control, improving performance using upstream wind measurements from LIDAR.

\cite{angeli2011average} established stability conditions for EMPC systems %and characterized average performance guarantees, 
providing essential foundations for controllers that optimize economic objectives rather than trajectory tracking. \cite{ellis2014tutorial} presented a tutorial bridging EMPC theory with practical implementation, addressing prediction horizon selection, cost function formulation, and computational considerations. \cite{gros2013economic} specifically applied economic NMPC to wind turbines by proposing a formulation for horizontal-axis wind turbines operating in Region 2 (below-rated wind speeds) with both pitch actuation and generator torque control.

Control-oriented research remains relatively limited for VAWTs. Intracycle control—varying rotor speed within a single revolution rather than holding it nominally constant—has been proposed as a means to improve power capture \citep{strom2017intracycle}. \cite{sadman2024intracycle} applied open loop intracycle RPM control to a 5-MW VAWT, for simultaneous power maximization and structural load constraint satisfaction without additional mechanical complexity. \cite{reeves2025intracycle} extended the work of Sakib et al. (2022) to analyze fatigue loads and demonstrated that open loop intracycle control can significantly reduce the torque ripple (i.e., generator torque fatigue loading) while still providing marginal power increases. These studies did not include wind fluctuations such as turbulence.

\cite{lao2022economic} introduced an ENMPC framework for a 5-MW VAWT that accounts for the dynamics of the rotor and represents the loads through aerodynamic force expressions. To address the inherent periodic behavior of VAWTs, this method employs Fourier-series approximations of aerodynamic coefficients and demonstrates promising results in a 5-MW design. However, the controller was evaluated only in closed-loop simulations using {exactly} the same model for both controller design and evaluation plant representation, rather than being validated against a fully coupled aero-structural dynamics simulator. {In addition, both of these models used the same hub-height wind speed.} This reliance on exactly the same  plant model for control design and its evaluation constitutes a key limitation, as controller performance may deteriorate in the presence of model–plant mismatch.

{Research gaps emerge from this literature review. First, most existing control applications to wind turbines predominantly employ switching strategies to implement different control laws depending on the wind speed; unified frameworks that seamlessly operate across all wind conditions through a single formulation are less common, particularly for VAWTs. Second, although ENMPC theory provides foundations for economic optimization and constraint handling independently, their integrated application to systems with multiple simultaneous constraints representing diverse physical phenomena and time scales has not been thoroughly investigated. In particular, limited attention has been given to evaluating ENMPC using high-fidelity evaluation models that capture the {fully-coupled aero-structural-rotor dynamics model using high-fidelity OLAF aerodynamics model, beam FEM, and general rotor dynamics model}.}

% \subsection{Contributions}

We address these research gaps as follows:

\begin{enumerate}
\item \textbf{Unified ENMPC:} {Following \cite{lao2022economic}, we design an ENMPC controller that operates seamlessly across the entire wind-speed envelope without requiring regime switching or gain scheduling, using generator-torque-only control for fixed-pitch VAWTs. This approach eliminates discontinuities associated with region-switching across varying operating wind conditions, which simplifies controller implementation while maximizing power and maintaining compliance with structural load constraints.}

\item \textbf{Rigorous Validation with Coupled Dynamics and full spatial-temporal wind distribution:} Unlike studies that test controllers on the same model used for design, we validate the proposed ENMPC within the OWENS framework, which incorporates fully coupled unsteady aerodynamics and structural dynamics. Simulations cover a wide range of wind conditions, with turbulence intensities specified according to the IEC~61400-1 wind turbine design standard \textcolor{black}{\citep{iec61400_2005}}. {In addition, while the ENMPC controller is given the wind speed at hub-height only, the evaluation is done using the entire spatial–temporal wind-speed distribution across the rotor.} This methodology incorporates model-plant mismatch and the evaluation results increase the confidence in the assessment of closed-loop performance.

\end{enumerate}

% \subsection{Paper Organization}

Therefore, the proposed framework provides a systematic means of evaluating how differences between the prediction model and the high-fidelity evaluation model affect controller performance. Specifically, the control-oriented prediction model consists of the aerodynamic response surfaces together with the reduced-order rigid body rotor dynamics, whereas the plant is the full nonlinear OWENS--OLAF platform, which captures the coupled system dynamics and relevant degrees of freedom, including aerodynamics and  structural elastodynamics modeled with beam FEM. In addition, the wind disturbance used in the prediction model is at single spatial point, while the evaluation model has the full spatial-temporal wind distribution acting on the rotor. This allows the sensitivity of the controller to inaccuracies in the prediction model to be assessed.

Note that the ENMPC employs a receding-horizon strategy in which the measured plant states are fed back to the optimizer at every sampling instant. Although this feedback mechanism cannot eliminate model--plant mismatch, it continuously updates the optimization based on the latest plant measurements, thereby compensating for prediction errors and improving robustness to modeling uncertainties compared with an open-loop optimization framework.

\color{black}

The remainder of this paper is organized as follows. Section II presents the VAWT system model and the development of control-oriented models. 
%based on aerodynamic response surfaces from CACTUS and OLAF. 
Section III formulates the Economic Nonlinear Model Predictive Control problem, detailing the objective function, constraints, and optimization approach. Section IV presents simulation results evaluating controller performance in various wind conditions and compares the two aerodynamic modeling approaches used by the ENMPC. Conclusions can be found in Section V.

\section{VAWT Model and Simulation Framework}\label{sec:model}

\subsection{5-MW Floating VAWT Configuration}\label{sec:vawt_design}

This study focuses on the torque control of a 5-MW VAWT developed at UT Dallas. The turbine employs a Darrieus-type configuration that features three tapered blades mounted on a direct-drive generator, eliminating the need for a gearbox and simplifying the drivetrain architecture \citep{sakib2022parked}. The design capitalizes on several inherent advantages of VAWTs for offshore applications, including: (i) a lower center of gravity that reduces overturning moments and enables smaller floating platforms, (ii) omnidirectional operation that eliminates complex yaw mechanisms, (iii) placement of heavy generator components at sea level rather than at hub height, and (iv) potentially lower levelized cost of energy through simplified support structures and reduced maintenance requirements.

\begin{figure}[htbp]
\centering
\includegraphics[width=0.45\textwidth]{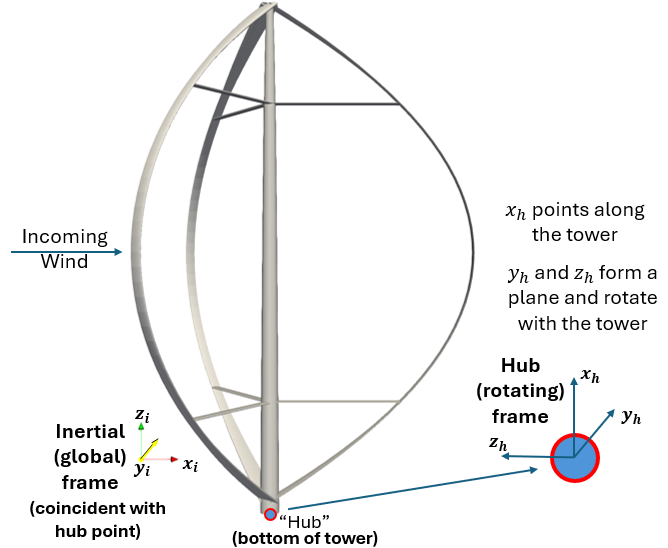} 
\caption{Schematic of the 5-MW VAWT}
\label{VAWT_coords}
\end{figure}

Fig.~\ref{VAWT_coords} illustrates the VAWT coordinate system and key geometric parameters.  
This configuration results in inherently periodic aerodynamic loading, with each blade experiencing cyclic variations in angle of attack, relative velocity, and aerodynamic forces as it rotates through the wind field. The primary turbine specifications are summarized in Table~\ref{tab:vawt_specs} (additional specifications and details of aerodynamic performance are in Sakib and Griffith, 2022).

%Note: the figure is commented to remove it from the PDF file but retained in LaTeX source file to preserve desired location

\begin{table}[htbp]
\centering
\caption{VAWT key specifications }
\label{tab:vawt_specs}
\begin{tabular}{lc}
\hline
\textbf{Parameters} & \textbf{Value} \\
\hline
Rated power & 5 MW \\
Number of blades & 3 \\
Rotor radius (maximum) & 54 m \\
Blade height & 132 m \\
Airfoil profile & NACA 0021 \\
Rotor solidity & 0.16 \\
Blade pitch & 0 deg \\
Cut-in wind speed & 5 m/s \\
Cut-out wind speed & 25 m/s \\
Yaw moment of inertia & 1.2E8 kgm$^2$ \\
\hline
\end{tabular}
\end{table}

\subsection{Fully Coupled Aero-Structural Simulation}\label{sec:owens}

\textcolor{black}{To evaluate the proposed ENMPC framework under realistic operating conditions, we employ the recently upgraded Offshore Wind/Water ENergy Simulator (OWENS.jl) \citep{owens2025}. OWENS.jl is an open-source simulation framework developed for the analysis and design of vertical-axis wind turbine systems for offshore, land-based, and marine hydrokinetic applications. The framework provides fully coupled aero-hydro-servo-elastic simulations, capturing interactions among aerodynamic loads, structural dynamics {using beam FEM}, hydrodynamic effects (for floating systems), and control system behavior.}

The aero-structural coupling in OWENS is particularly critical for VAWTs, where the periodic aerodynamic loading induces cyclic structural deflections that, in turn, modify the effective aerodynamic environment seen by the blades. This two-way coupling can significantly influence both power production and structural loads, especially during transient maneuvers initiated by the controller. By simulating the closed-loop system in OWENS with all relevant degrees of freedom active, we introduce realistic model-plant mismatch between the reduced-order control-oriented model used by the ENMPC and the high-fidelity plant dynamics. This approach provides a better assessment of the robustness of the controller than evaluations using the same model for both controller design and VAWT simulation, as employed in previous studies \citep{lao2022economic}.

 Prediction of aerodynamic forces is essential for nonlinear simulations, the generation of aerodynamic response surfaces, and the development of the simplified control-oriented models used in the ENMPC framework. In this study, the state-of-the-art aerodynamic tool OLAF (cOnvecting LAgrangian Filaments) \citep{shaler2020olaf} is integrated into the OpenFAST framework and accessible within OWENS through the OWENS-OpenFAST-Wrappers.jl interface. OLAF employs a free-vortex wake formulation in which the wake is discretized into Lagrangian vortex filaments that convect, stretch, and diffuse according to the local flow field.

\subsection{Control-Oriented State-Space Model of VAWT}\label{sec:control_model}
{The reduced-order, control-oriented model is adopted to ensure computational tractability for MPC implementation while retaining the dominant aerodynamic characteristics necessary for power prediction and structural loads. High-fidelity aeroelastic models such as OWENS incorporate fully coupled aerodynamic and structural dynamics with a large number of degrees of freedom, making their direct use in online optimization computationally prohibitive. {Therefore, aerodynamic forces and power predictions from the high-fidelity model are generated offline and used to construct response surfaces that parameterize the reduced-order ENMPC model}.}
The VAWT is controlled exclusively through generator torque modulation, as the blades have fixed pitch. This section presents the state-space formulation, aerodynamic modeling approach, and operational and structural constraints incorporated into the ENMPC optimization.

\subsubsection{Rotor Dynamics:}

The control-oriented model represents the rotor dynamics as a three-state nonlinear system {\citep{lao2022economic}}:
\begin{equation}
\label{eq:state_space}
\left\{
\begin{aligned}
\dot{\theta} &= \omega, \\
\dot{\omega} &= \frac{1}{I}\left(T_{\text{aero}}(\lambda,\theta) - T_{\text{gen}}\right), \\
\dot{T}_{\text{gen}} &= u,
\end{aligned}
\right.
\end{equation}

where the state vector $\mathbf{x} = [\theta, \omega, T_{\text{gen}}]^\top$ comprises
$\theta \in [0, 2\pi)$, the azimuthal position of the reference blade (rad);
$\omega$, the rotor angular velocity (rad/s); and
$T_{\text{gen}}$, the generator torque (N$\cdot$m).
The control input is $u$, the rate of change of generator torque (N$\cdot$m/s).
The rotor inertia $I$ (kg$\cdot$m$^2$) represents the combined rotational inertia of the blades, shaft, and rotating generator components. {The VAWT system is direct drive with no gearbox.}

The aerodynamic torque $T_{\text{aero}}$ represents the driving force extracted from the wind and exhibits strong dependence on both the tip-speed ratio $\lambda$ and the instantaneous azimuthal position $\theta$ due to the periodic nature of VAWT aerodynamics. This dependency is captured through aerodynamic response surfaces as detailed below.

\subsubsection{Aerodynamic Torque Model:}

The aerodynamic torque acting on the rotor is modeled as {\citep{lao2022economic}}
\begin{align}
T_{\text{aero}} &= \frac{1}{2}\rho A R \, C_T(\lambda,\theta) \, U_\infty^2, \label{eq:T_aero} \\
C_T(\lambda,\theta) &= \frac{C_P(\lambda,\theta)}{\lambda}, \label{eq:CT_CP_relation}
\end{align}
where:
\begin{itemize}
    \item $\rho$: air density (kg/m³),
    \item $A$: rotor sweeping area (m²),
    \item $R$: rotor radius (m),
    \item $U_\infty$: free-stream wind speed (m/s),
    \item $\lambda = \omega R / U_\infty$: tip-speed ratio,
    \item $C_T(\lambda,\theta)$: aerodynamic torque coefficient,
    \item $C_P(\lambda,\theta)$: aerodynamic power coefficient.
\end{itemize}

The power coefficient $C_P(\lambda,\theta)$ characterizes the aerodynamic efficiency of the rotor—the fraction of wind power passing through the swept area that is converted to mechanical shaft power. For VAWTs, $C_P$ varies significantly with azimuthal position $\theta$ due to cyclic variations in blade angle of attack, relative velocity, and wake interactions as each blade traverses the upwind and downwind sides of the rotor disk. Additionally, $C_P$ strongly depends on the tip-speed ratio $\lambda$, which governs the overall operating point of the turbine.

\subsubsection{Aerodynamic Response Surfaces:}

\begin{figure}[ht] % [b] forces it to the bottom of the page
    \centering
        \centering
        \includegraphics[width=.9\linewidth]{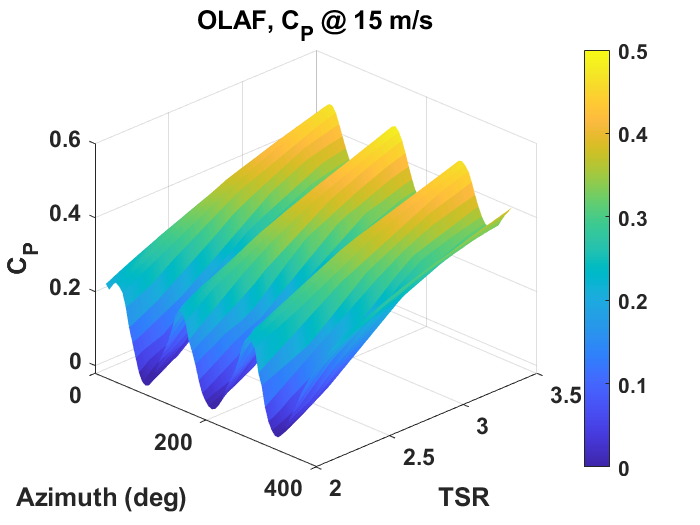}
        \caption{\textcolor{black}{Power coefficient surface generated using OLAF.}}
        \label{fig:CP_OLAF}
\end{figure}

To capture the complex, nonlinear relationship $C_P(\lambda, \theta)$ in a computationally efficient form suitable for real-time optimization, we employ two-dimensional response surfaces (lookup tables) generated from high-fidelity aerodynamic simulations. {These response surfaces are constructed by executing comprehensive parametric sweeps using OWENS-OLAF.
Fig.~\ref{fig:CP_OLAF} presents the $C_P(\lambda, \theta)$ surfaces for the 5-MW VAWT design at $U_\infty$ = 15 m/s wind speed. In this study, OLAF aerodynamics are treated as the reference model for performance evaluation because OLAF is coupled with the structural dynamics in OWENS, thereby enabling fully coupled aero-structural simulations.} Response surfaces are also generated for the force coefficients $C_{F_x}(\lambda, \theta)$ and $C_{F_y}(\lambda, \theta)$, {that, as shown below, are used to calculate the thrust force $F_x$ and the lateral force $F_y$ required to evaluate the constraints.} 

%Note: this figure is commented but caption kept in the LaTex file to identify location

\subsubsection{Aerodynamic Loads and Moments:}

The ENMPC formulation explicitly enforces constraints on the aerodynamic loads to ensure that the VAWT operates within its prescribed design limits. {The analytical formulations for the aerodynamic loads adopted in this study are essentially the same as those presented in \cite{lao2022economic}. The primary difference lies in the approach used to generate the underlying aerodynamic data for constructing the response surfaces.} Three critical aerodynamic load quantities are considered as constraints:

\textbf{Thrust Force ($F_x$):} The thrust force acts in the direction of the mean wind and represents the primary horizontal force exerted on the rotor and tower structure. Excessive thrust can lead to tower fatigue, foundation overloading (critical for floating platforms), or structural failure. The thrust force is modeled as:
\begin{equation}
F_x = \frac{1}{2} \rho A \, C_{F_x}(\lambda, \theta) \, U_\infty^2,
\label{eq:Fx}
\end{equation}
where $C_{F_x}(\lambda, \theta)$ is the thrust force coefficient, calculated with the OWENS-OLAF aerodynamics module.

\textbf{Lateral Force ($F_y$):} The lateral (side-to-side) force acts perpendicular to the mean wind direction and arises from asymmetric loading as blades pass through different azimuthal positions. While typically smaller in magnitude than $F_x$, lateral forces contribute to bi-axial bending of the tower and can excite structural modes perpendicular to the wind direction. The lateral force is expressed as:
\begin{equation}
F_y = \frac{1}{2} \rho A \, C_{F_y}(\lambda, \theta) \, U_\infty^2,
\label{eq:Fy}
\end{equation}
where $C_{F_y}(\lambda, \theta)$ is the lateral force coefficient, calculated with the OWENS-OLAF aerodynamics module.

\textbf{Overturning Moment ($M_t$):} The overturning moment at the tower base results from the combined horizontal forces $F_x$ and $F_y$ acting at the rotor center of mass, typically located at mid-height $H/2$. For conservative design, we compute the moment arm as the full blade height $H$. The overturning moment is given by:
\begin{equation}
M_t = H \sqrt{F_x^2 + F_y^2},
\label{eq:Mt}
\end{equation}
which represents the magnitude of the resultant moment vector about the tower base. This quantity is critical for floating platform stability, as excessive overturning moment can induce large pitch/roll motions or exceed mooring line capacity.

{The response surfaces for $C_P$, $C_{F_x}$, and $C_{F_y}$ are used to construct the control-oriented model together with the reduced-order rotor dynamics, as described in Eq.~(1). Plant-model mismatch arises because the control-oriented model does not have information of the structural/elasto- dynamics properties of the {blades, struts and tower degrees of freedom} available in OWENS-OLAF, which is the high-fidelity simulator used to evaluate closed loop performance. In addition, the response surfaces for control are derived solely from the steady-state aerodynamic responses of OWENS-OLAF.} 

{\section{Control strategies for VAWTs}}
\subsection{Baseline operating control strategy}

\color{black}
The baseline operating strategy adopted in this study follows a variable-speed stall-controlled control structure similar to that described in \cite{sadman2024intracycle}. The primary objective is to maintain operation at the maximum power coefficient, $C_p^{\max}$, over the widest possible range of wind speeds in order to maximize energy capture.
Under below-rated wind conditions, the rotor speed is regulated to track the optimal tip-speed ratio ($\lambda$) corresponding to $C_p^{\max}$. As the wind speed increases, the rotor speed eventually reaches a prescribed constant value. The transition is selected such that two conditions are satisfied: (1) the rated power is achieved at the rated wind speed (defined here as 5~MW at $15~\mathrm{m/s}$), and (2) the rotor naturally enters aerodynamic stall at higher wind speeds, thereby limiting further power growth.
Beyond this transition point, the rotor speed is held approximately constant (constant RPM). {This operating strategy serves as the baseline condition for comparison, and the load constraints used in the ENMPC formulation are derived from simulations of the baseline strategy over a range of steady wind speeds from 5~m/s to 25~m/s.}
\color{black}

\subsection{Economic Nonlinear MPC Formulation }

The primary objective of the wind turbine controller is to maximize the generated electrical power,
\begin{equation}
P_{\mathrm{gen}} = T_{\mathrm{gen}}\,\omega - c_{\mathrm{loss}}\,T_{\mathrm{gen}}^{2}
\end{equation}
where the first term represents the mechanical power converted by the generator, and the second term accounts for electrical losses. The coefficient $c_{\mathrm{loss}}$ characterizes generator losses, such as resistive losses ($i^{2}R$). The resulting MPC objective function is given by
% \begin{equation}
% J_1 = \frac{1}{2} I \omega(t_0 + T)^2 + \int_{t_0}^{t_0+T} \left( P_{\mathrm{gen}} - c_u u^2 - \|S\|_{C_s}^2 \right)\, d\tau
% \end{equation}
\begin{equation}\label{performance_index}
J_1 =
\int_{t_0}^{t_0+T}
\left(
P_{\mathrm{gen}}
- c_u u^2
- \|S\|_{C_s}^2
\right)\, d\tau
+
\frac{1}{2} I\,\omega^2(t_0+T).
\end{equation}
{where $T$ denotes the prediction (optimization) horizon, $t_0$ is the initial time at each control sampling instant, $c_u$ is the control input penalty coefficient, and $C_s$ is the weighting matrix associated with the slack variables. The objective function consists of four components: (i) the generated energy $P_{\mathrm{gen}}$ over the prediction horizon, (ii) a penalty on the generator torque rate $c_u u^2$ to promote smooth control actions and reduce actuator effort, (iii) a penalty $\|S\|_{C_s}^2$ on the slack variables to discourage constraint violations while maintaining optimization feasibility, and (iv) kinetic energy of the rotor at the end of optimization
cycle. This term encourages the controller to maintain an appropriate amount of stored kinetic energy at the end of the optimization horizon, thereby improving the economic performance over successive receding-horizon optimizations while avoiding excessive energy extraction near the end of the horizon. {The decision variables of the MPC problem are the generator torque-rate commands, $u(t_0),\ldots,u(t_0+T)$, over the prediction horizon.} }

Operating constraints are enforced on the rotor and generator states, including bounds on rotor speed and generator torque. Additionally, the average rotor speed over the prediction horizon is limited to the rated value.
\begin{subequations}
\begin{align}
\theta(T) &\leqslant \theta_0 + \omega_{\mathrm{rated}}T, \label{eq:9a} \\
\omega_{\min} &\leqslant \omega \leqslant \omega_{\max}, \label{eq:9b} \\
-u_{\max} &\leqslant u \leqslant u_{\max}, \label{eq:9c} \\
0 &\leqslant T_{\mathrm{gen}} \leqslant T_{\mathrm{gen,max}}. \label{eq:9d}
\end{align}
\end{subequations}
where $\omega_{\min}$ and $\omega_{\max}$ denote the minimum and maximum allowed rotor speeds, respectively. The maximum control input $u_{\max}$ and the maximum generator torque $T_{\mathrm{gen,max}}$ are determined by the generator characteristics. Furthermore, the aerodynamic forces and the overturning moment are constrained to prevent excessive loading. These constraints are given by
\begin{align}
0 \leqslant F_x &\leqslant F_{x,\text{max}}, \tag{10a} \\
-F_{y,\text{max}} \leqslant F_y &\leqslant F_{y,\text{max}}, \tag{10b} \\
M_t &\leqslant M_{t,\text{max}}. \tag{10c}
\end{align}
The load constraints $F_{x,\max}, F_{y,\max}, M_{t,\max}$ are defined as functions of the {measured} wind speed $V$. To determine the bounds on these forces, the rotor is simulated using OLAF over sufficiently long time horizons at various wind speeds under the baseline operating control strategy. The resulting steady-state load extrema are then used to establish the corresponding wind-speed-dependent constraint limits for the ENMPC controllers.

{ The primary objective of the proposed economic MPC is to maximize energy capture while maintaining structural loads within acceptable limits. Rather than incorporating these load quantities directly into the objective function with weighting factors, they are imposed as explicit inequality constraints. This formulation guarantees that the structural load limits are satisfied throughout the optimization while avoiding the need to tune multiple weighting parameters, whose selection is nontrivial.}

\textbf{Soft Constraints:}  
In practice, the wind speed is stochastic and strictly enforcing constraints may be challenging. The optimization problem can become unfeasible if these constraints are violated due to stochastic exogenous disturbances. This issue can be addressed by softening the constraints. A common approach is to introduce slack variables \(s\), which allow controlled violations of the constraints:
\begin{align}
\theta(T) &\leqslant T\omega_{\text{rated}} + \theta_0 + s_{\theta}, & s_{\theta} &\geqslant 0, \tag{11a} \\
\omega_{\text{min}} - s_{\omega} &\leqslant \omega \leqslant \omega_{\text{max}} + s_{\omega}, & s_{\omega} &\geqslant 0, \tag{11b} \\
F_x &\leqslant F_{x,\text{max}} + s_{F_x}, & s_{F_x} &\geqslant 0, \tag{11c} \\
-F_{y,\text{max}} - s_{F_y} &\leqslant F_y \leqslant F_{y,\text{max}} + s_{F_y}, & s_{F_y} &\geqslant 0, \tag{11d} \\
M_t &\leqslant M_{t,\text{max}} + s_{M_t}, & s_{M_t} &\geqslant 0, \tag{11e}
\end{align}
{Specifically, $S$ in Equation~(8) denotes the vector of nonnegative slack variables associated with the softened state and structural load constraints, i.e.,
\[
S=\begin{bmatrix}
s_{\theta} & s_{\omega} & s_{F_x} & s_{F_y} & s_{M_t}
\end{bmatrix}^{\!\top},
\]
where each slack variable corresponds to the associated soft constraint defined in Equation~(11). The quadratic penalty term $\|S\|_{C_s}^2$ penalizes constraint violations through the weighting matrix $C_s$, thereby discouraging violations while preserving optimization feasibility under stochastic exogenous disturbances.}

\section{Simulation and Evaluation}
\begin{figure}[ht]
\centering
\includegraphics[width=\linewidth]{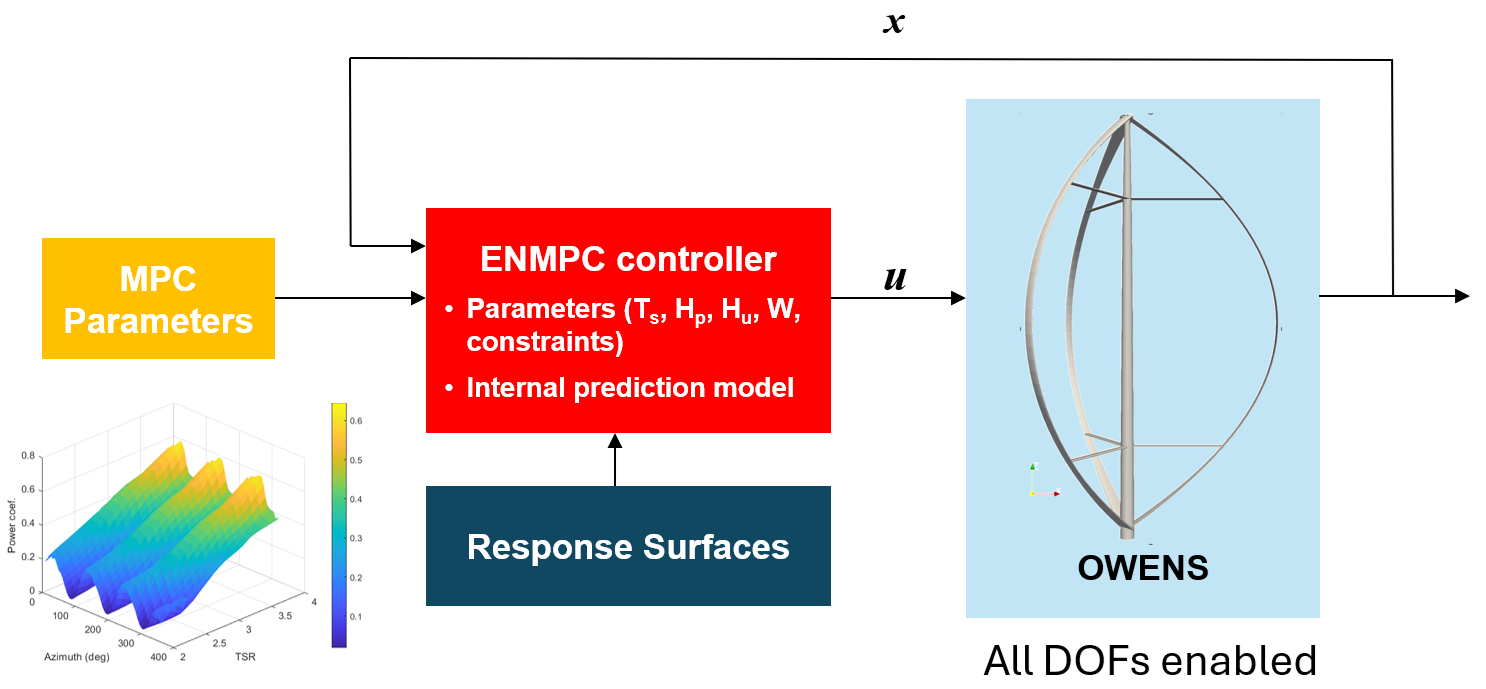} 
\caption{ENMPC control diagram including the high-fidelity plant model}
\label{ENMPC}
\vspace{-.35cm}
\end{figure}

Fig.~\ref{ENMPC} illustrates the implementation of the ENMPC controller for the VAWT within the OWENS environment as the plant for control evaluation. The controller maximizes energy capture over a moving horizon $T$ corresponding to one rotor revolution, while enforcing operational constraints on rotor speed, thrust force, side-to-side force, and overturning moment, and accounting for power losses.
{As explained in section 2.3}, the controller employs internal prediction models that rely on pre-computed response surfaces in the form of multidimensional look-up tables of aerodynamic coefficients ($C_P$, $C_{F_x}$, $C_{F_y}$), which is a simplification leading to our control-oriented model. \textcolor{black}{These surfaces are generated using the OWENS-OLAF aerodynamic tool over a range of wind and rotor speeds.}

%Note: this figure is commented but caption kept in the LaTex file to identify location

{The proposed ENMPC does not assume perfect knowledge of future wind conditions. Instead, the controller uses the current estimates of wind
speed, which are assumed to remain constant over the prediction horizon.
No future wind preview information is assumed
in the present study. }
{The resulting nonlinear optimization problem in the ENMPC is solved using the IPOPT (Interior Point OPTimizer) solver through the JuMP optimization framework in Julia.} 

{For vertical-axis wind turbines, the aerodynamic forces and generated power exhibit inherent periodicity with respect to rotor azimuth due to the cyclic variation in blade angle of attack during each revolution. Therefore, a prediction horizon $T$ corresponding to one rotor revolution is selected, allowing the ENMPC to capture the complete aerodynamic loading cycle and associated energy production within each optimization problem. This horizon provides sufficient prediction capability to optimize energy extraction while satisfying structural load constraints over an entire aerodynamic cycle, without incurring the additional computational burden associated with longer prediction horizons.}

{The weighting coefficients in the performance index~(\ref{performance_index}) were tuned iteratively through extensive simulation studies to achieve a satisfactory balance among energy production, control performance, and constraint satisfaction across the full operating range, in the presence of the turbulent wind input. For completeness and reproducibility, all ENMPC tuning parameters are summarized in Table~\ref{tab:MPC_params}.}

\begin{table}[h!]
\centering
\caption{MPC tuning parameters}
\label{tab:MPC_params}
\begin{tabular}{lc}
\hline
\textbf{Parameters} & \textbf{Value} \\
\hline
Prediction horizon (seconds) & 8.2  \\
Sampling time (seconds) & 0.2 \\
Prediction horizon steps & 41  \\
Control horizon steps & 41 \\
Control weight ($c_u$) & 1E-6 \\
Slack variable weight ($C_s$) & diag([100, 1, 1, 1, 1])  \\
\hline
\end{tabular}
\end{table}

%Note: this figure is commented but caption kept in the LaTex file to identify location
\begin{figure*}[ht] % Remember: figure* usually prefers [t] over [b]
    \centering    
    \includegraphics[width=1\textwidth, trim={5.5cm 0 1.5cm 1.5cm}, clip]{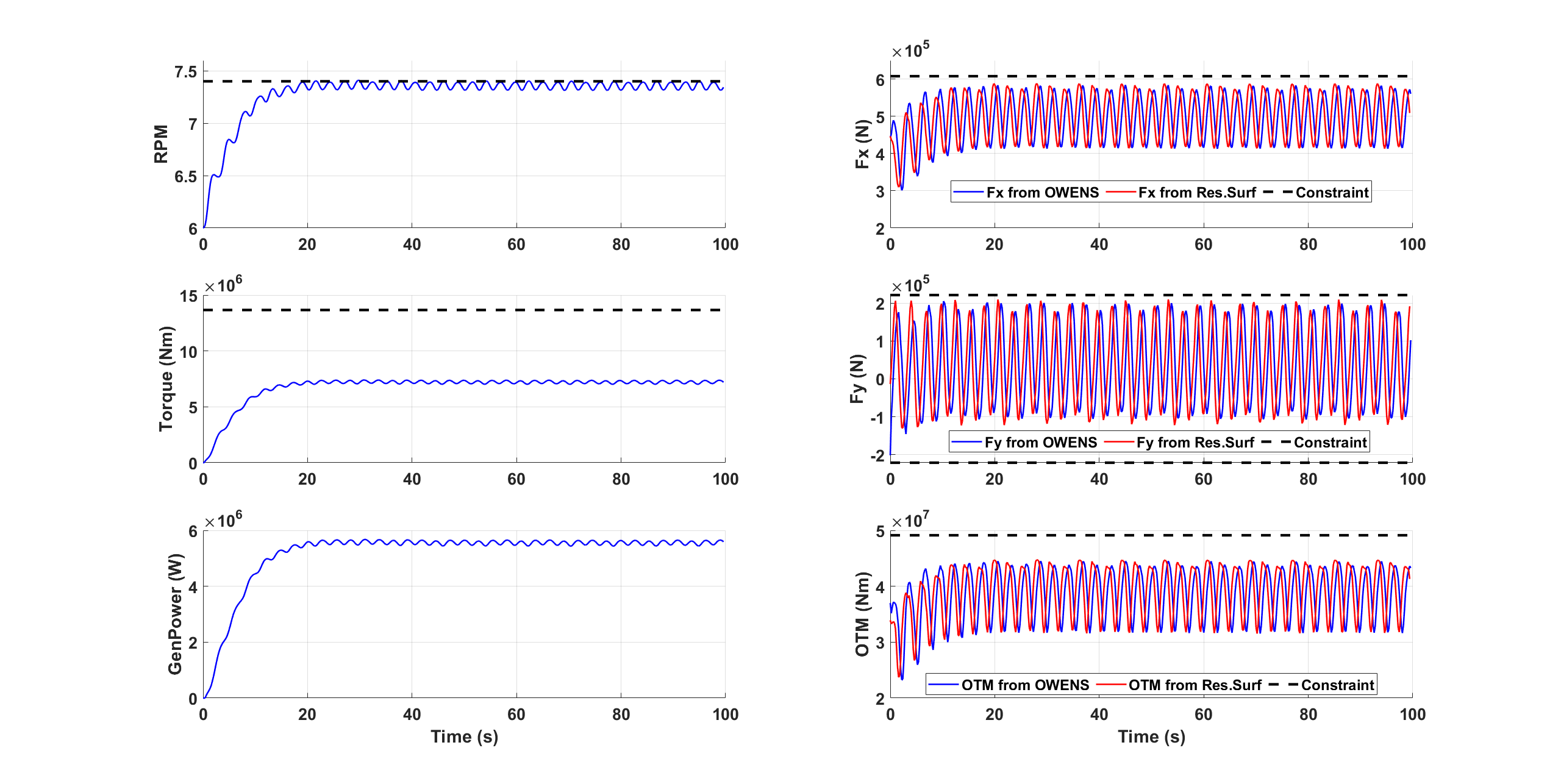}
    \vspace{-0.4 in}
    \caption{{ENMPC responses under steady wind conditions, $U_\infty = 15$ m/s. }}
    \label{fig:owens_steady_15ms}
\end{figure*}
%Note: this figure is commented but caption kept in the LaTex file to identify location
% lot_error_bar_data_from_OWENS3f2.m
\begin{figure*}[t] % Remember: figure* usually prefers [t] over [b]
    \centering
    \includegraphics[width=1\textwidth, trim={5.5cm 0 5.5cm 1.5cm}, clip]{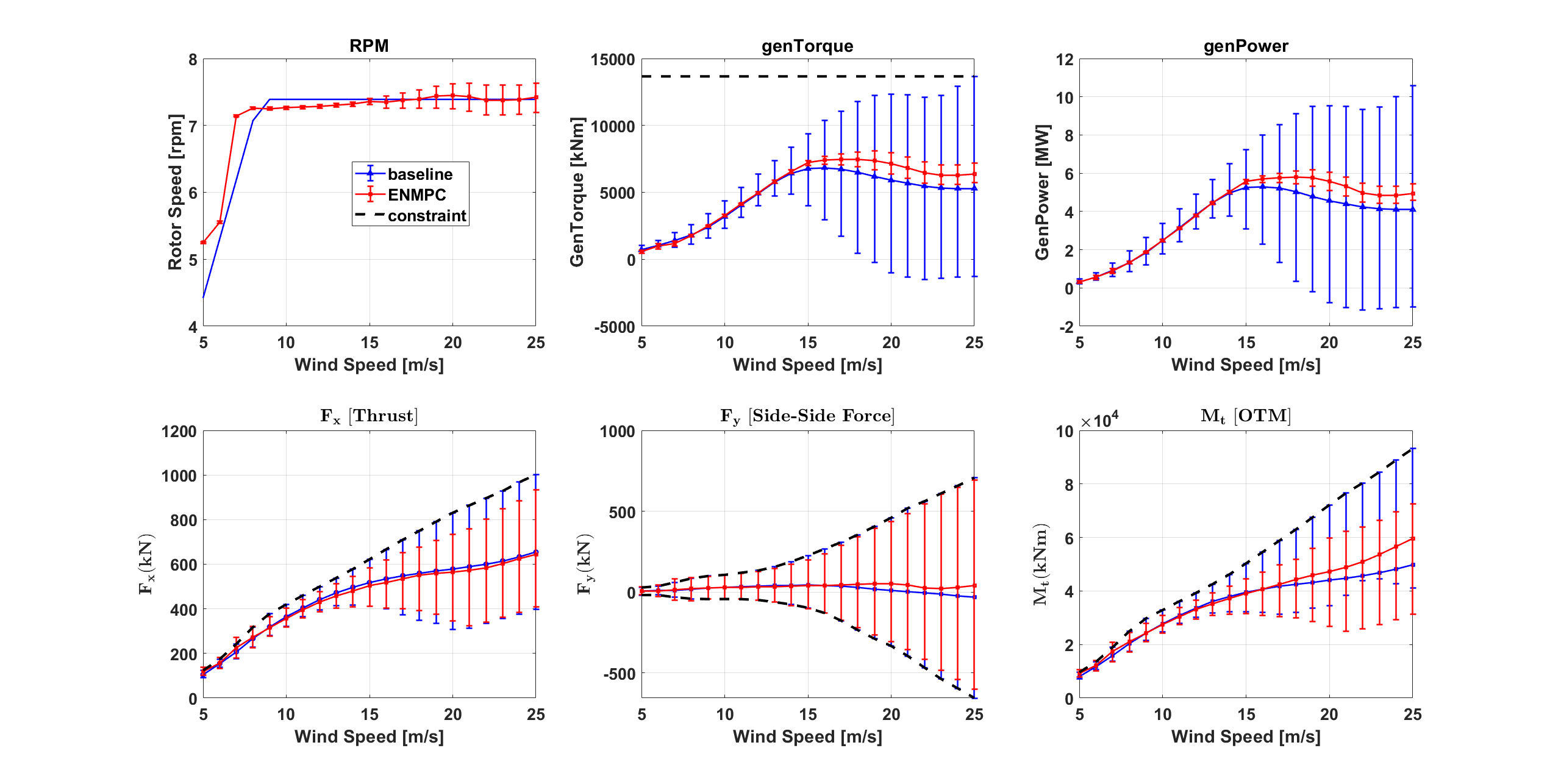}
        %\vspace{-0.4 in} %enable this space reduction if the figure is to appear in this location
\caption{Average ($\cdot$) and Min-max range ($|$) of the closed-loop responses under different steady wind conditions,  $U_\infty = 5$--$25$~m/s.}
    \label{fig:owens_error_bar}
\end{figure*}
For evaluation, the VAWT is simulated in OWENS-OLAF with all degrees of freedom enabled, including aerodynamic and structural dynamics. The structural response is modeled using the high-fidelity \emph{Geometrically Exact Beam Theory} (GEBT), which employs local displacement measures, exact coordinate transformations, and orthogonal virtual rotations to accurately capture large rotations and large displacements in flexible structures. This high-fidelity, fully coupled model enables a comprehensive evaluation of ENMPC performance across a wide range of wind conditions.

\subsection{Steady wind conditions}

\subsubsection{Steady wind condition $U_\infty = 15$~m/s:}
Fig.~\ref{fig:owens_steady_15ms} shows the closed-loop performance of the ENMPC controller. {To illustrate the model-plant mismatch, the right columns of these figures compare the loads obtained from the OWENS simulations with all degrees of freedom enabled (blue) against the corresponding load estimates from the response-surface models used by the controllers (red).}
As shown in Fig.~\ref{fig:owens_steady_15ms}, both the estimated and true loads remain within the prescribed limits. In terms of power performance, the ENMPC controller achieves a mean power of 5.6~MW with a very small standard deviation of 0.08~MW, corresponding to only 1.4\% of the mean power. {These results demonstrate the effectiveness of the ENMPC controller in handling model-plant mismatch while maintaining high and consistent power output.}

\subsubsection{Swept steady wind conditions $U_\infty = 5$--$25$ m/s:}
Fig.~ \ref{fig:owens_error_bar} compares the closed-loop performance of the OWENS-based ENMPC controller against the baseline operating control strategy throughout the full operational wind speed range from cut-in (5~m/s) to cut-out (25~m/s). The results are shown as bar plots, where the solid marker represents the mean value over one rotor revolution and the vertical bar indicates the corresponding peak-to-peak cyclic variation (minimum to maximum) during that revolution.

The generator power curves confirm that ENMPC achieves baseline mean power with much less fluctuations. The same conclusion applies to the generator torque, which intuitively leads to reduced fatigue loading. 
{\bf A notable advantage of the ENMPC is the substantial reduction in cyclic power variation, as evidenced by the shorter vertical bars.} This enhanced power smoothness improves grid integration and overall power quality. The superior performance stems from the use of response surfaces derived from the same aerodynamic tool (OLAF) employed in the closed-loop plant simulator (OWENS). This model consistency enables the controller to more effectively compensate for the inherent cyclic aerodynamic loads of the VAWT and produce a smoother power output—even though power fluctuations are not explicitly penalized in the economic objective.

Fig.~\ref{fig:owens_error_bar} illustrates that the thrust force ($F_x$), side-to-side force ($F_y$), and overturning moment (OTM) all increase with wind speed, consistent with their quadratic dependence on $U_\infty$ in~\eqref{eq:Fx}--\eqref{eq:Mt}. Across the wind speed range, the ENMPC generally produces lower loads than the baseline operating strategy. The side-to-side force exhibits the largest relative cyclic variation, spanning both negative and positive values due to alternating lateral loads over the rotor azimuth. The overturning moment grows with wind speed but remains within prescribed limits for both controllers. {This moment is dominated by the thrust force.} 

These results highlight the effectiveness of the proposed ENMPC framework relative to the loads of the baseline operating strategy.

\subsection{Turbulent wind conditions}
\begin{figure}[ht]
\centering
\includegraphics[width=.8\linewidth,trim={0cm 0cm 0cm .2cm}, clip]{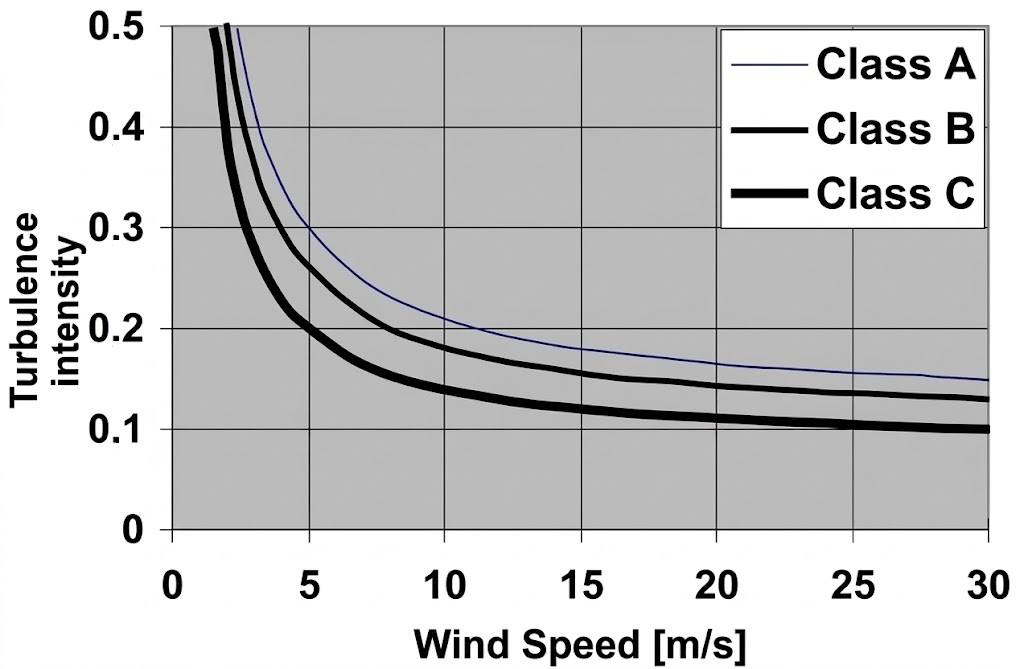} 
\vspace{-.15in}
\caption{{Variation of turbulence intensity $T_I$ with mean wind speed $U_\infty$ (IEC)}}
\label{fig:IEC_turb}
\end{figure}

To evaluate the robustness of the proposed ENMPC framework under realistic atmospheric conditions, closed-loop simulations are performed using turbulent wind fields generated by TurbSim \citep{jonkman2014turbsim} based on the IEC Kaimal spectral model for Class C turbulence (Fig.~\ref{fig:IEC_turb}).
%Note: this figure is commented but caption kept in the LaTex file to identify location

%Note: this figure is commented but caption kept in the LaTex file to identify location
\begin{figure}[h]
\centering
\includegraphics[width=1.05\linewidth,trim={.5cm 0 0cm 0}, clip]{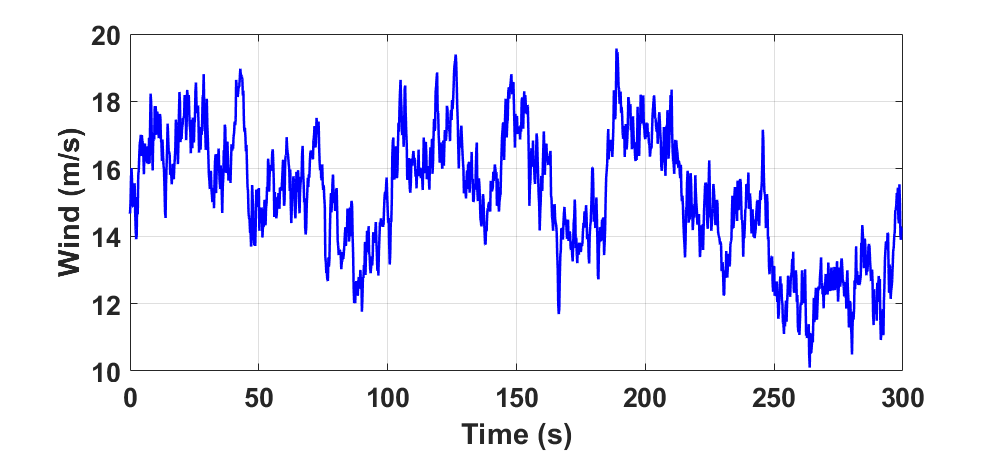} 
\caption{Turbulent wind $U_\infty = 15$ m/s, $T_I = 12\%$}
\label{fig:turb_15ms}
\end{figure}

%Note: this figure is commented but caption kept in the LaTex file to identify location
\begin{figure*}[t] % Remember: figure* usually prefers [t] over [b]
    \centering    
    \includegraphics[width=1\textwidth, trim={6.5cm 0 5.5cm 1.5cm}, clip]{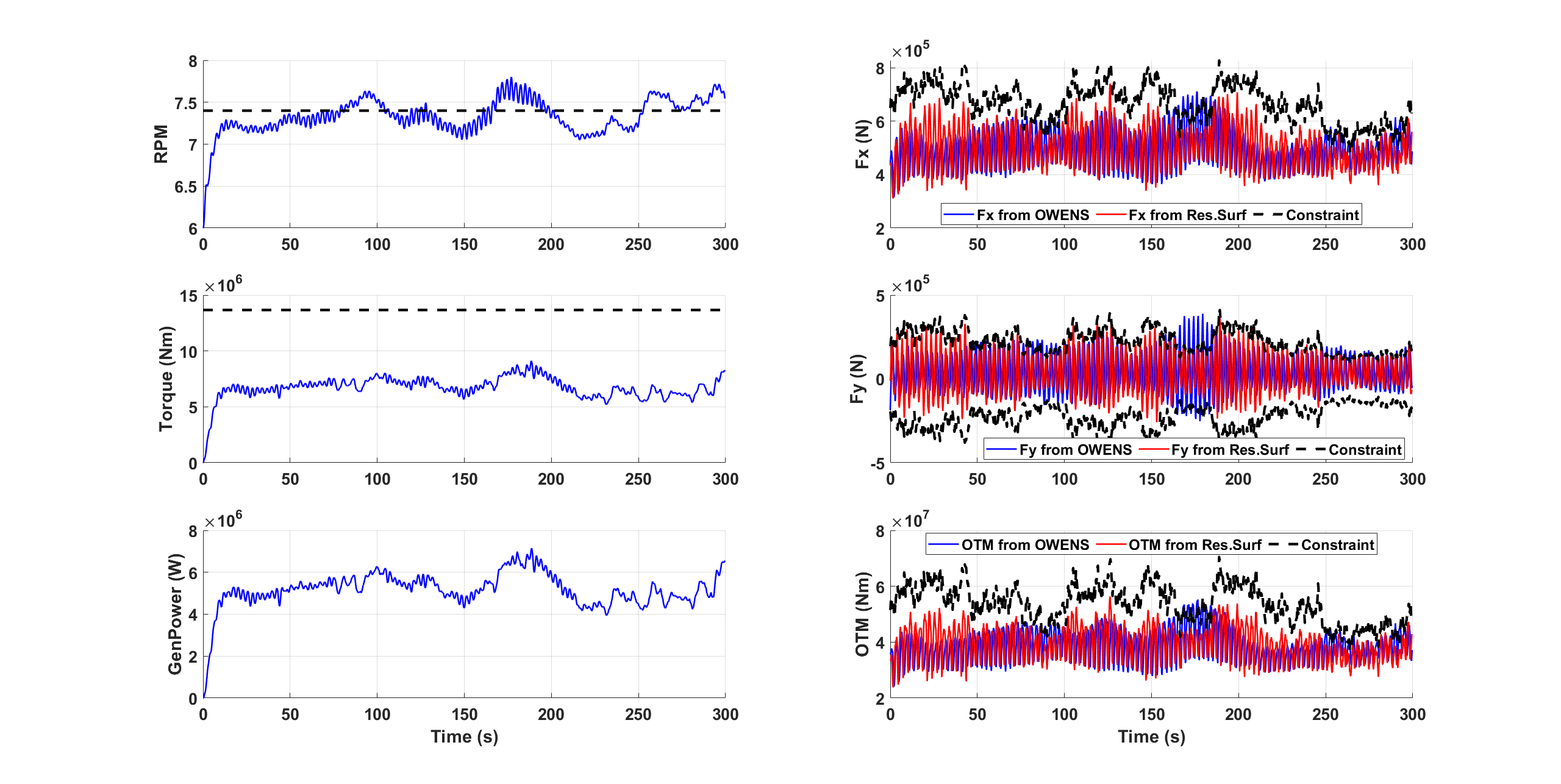}
    \vspace{-0.4 in}
    \caption{ENMPC responses under turbulent wind conditions, $U_\infty = 15$ m/s and $T_i = 12\%$}
    \label{fig:owens_turb_15ms}
\end{figure*}

%Note: this figure is commented but caption kept in the LaTex file to identify location
% plot_error_bar_data_from_OWENS3f3.m
\begin{figure*}[t] % Remember: figure* usually prefers [t] over [b]
    \centering
    \includegraphics[width=1\textwidth, trim={5.5cm 0 5.5cm 1.5cm}, clip]{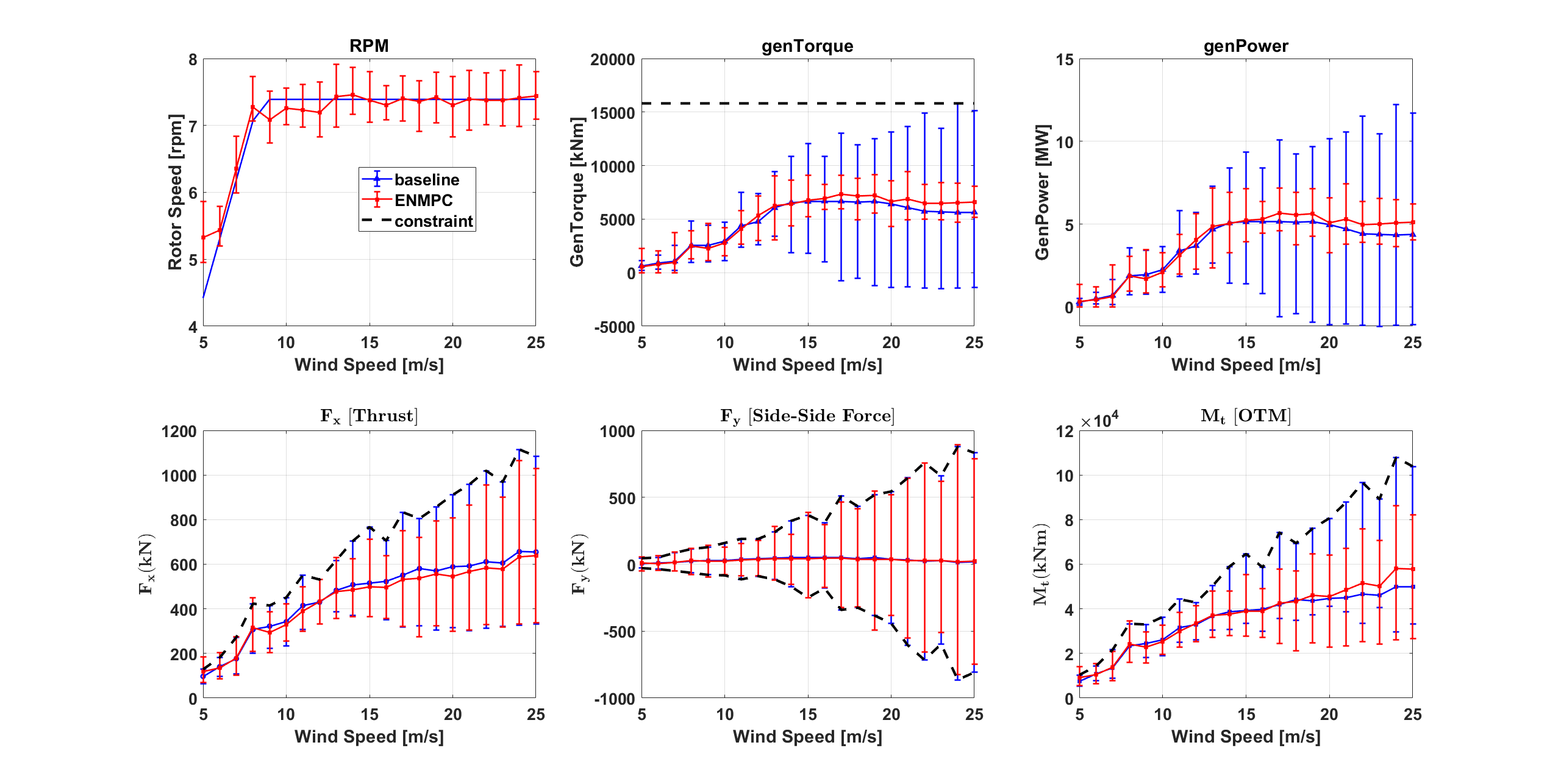}
        %\vspace{-0.4 in} %enable this spaceing if the figure goes in this location
\caption{{Average ($\cdot$) and min-max range ($|$) of the closed-loop responses under the turbulent wind conditions from Fig.~\ref{fig:IEC_turb} for $U_\infty = 5$--$25$~m/s, compared to the baseline operating strategy under the same conditions.} }
    \label{fig:owens_turb_sweep}
\end{figure*}
% \vspace{-0.1in}

%Note: this figure is commented but caption kept in the LaTex file to identify location
% plot_inter_quartile_range_from_OWENS3f3.m
\begin{figure*}[t] % Remember: figure* usually prefers [t] over [b]
    \centering
    \includegraphics[width=1\textwidth, trim={5.5cm 0 5.5cm 1cm}, clip]{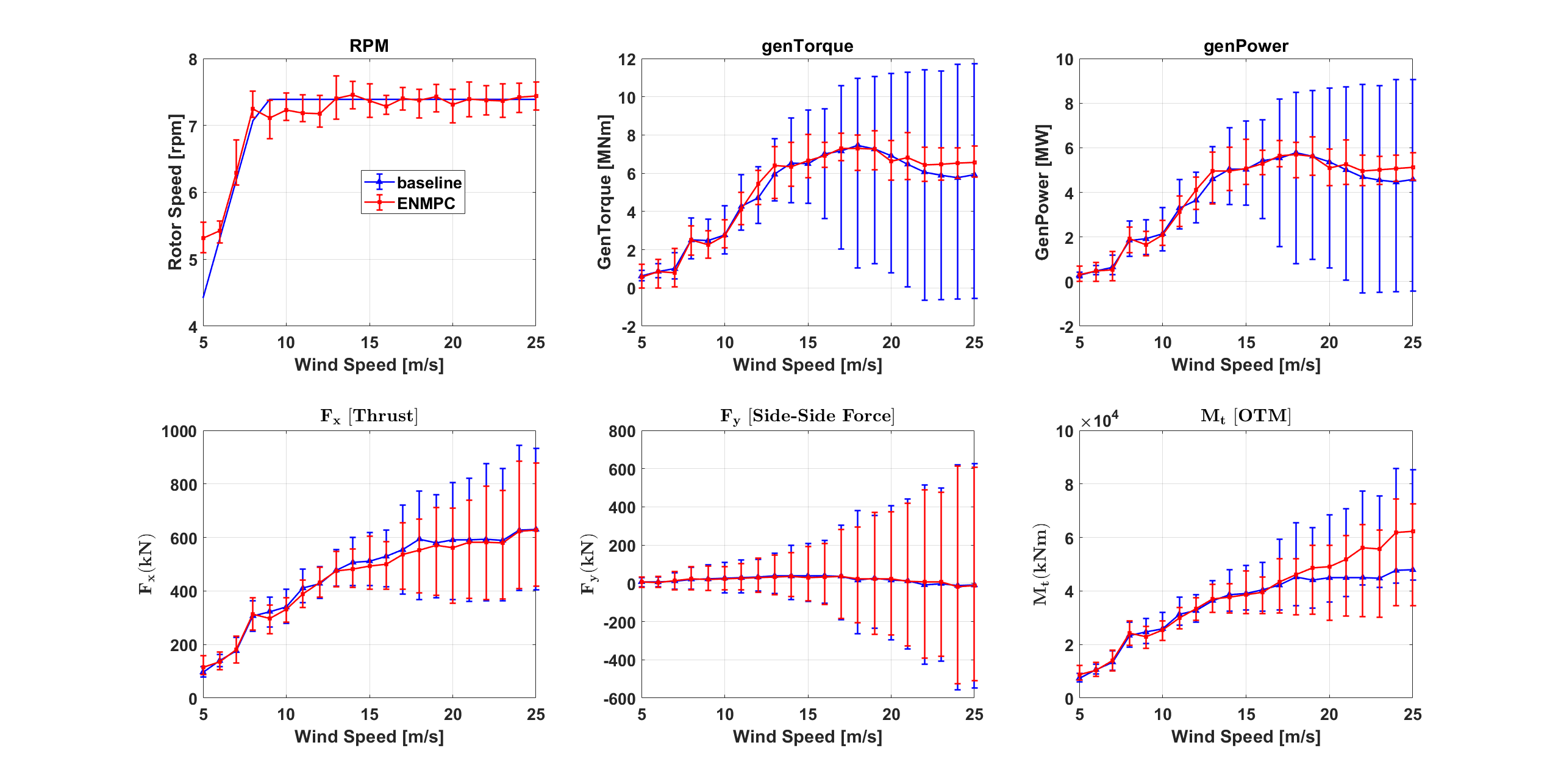}
        %\vspace{-0.4 in} %enbale this spacing if the figure goes in this location
\caption{{Median ($\cdot$), and 10th to 90th percentile range ($|$) of the closed-loop responses under the turbulent wind conditions from Fig.~\ref{fig:IEC_turb} for $U_\infty = 5$--$25$~m/s, compared to the baseline operating strategy under the same conditions. }}
    \label{fig:owens_turb_sweep_IQR}
\end{figure*}

\subsubsection{Turbulent Condition $U_\infty = 15$ m/s, $T_I = 12\%$:}\label{sec:turbulent_results}
The mean wind speed is set to 15~m/s with a turbulence intensity of $T_I = 12\%$, representing moderately turbulent offshore conditions (Fig.~\ref{fig:turb_15ms}). Closed-loop time histories of key response variables and constraints are shown in Fig.~\ref{fig:owens_turb_15ms} over a 300-second simulation horizon. The turbulent wind speed varies approximately between 10~m/s and 20~m/s. The controller responds effectively to these fluctuations, with the rotor speed modulating accordingly while remaining close to the rated value of 7.4~RPM. The ENMPC continuously adjusts the generator torque to balance energy capture and constraint satisfaction, with the torque approaching—but not exceeding—the upper bound during high-wind excursions.

The bottom panel shows the generated power. Over the simulation period, the mean power is 5.2~MW with a standard deviation of 0.72~MW (14\% of the mean), demonstrating stable power regulation under significant wind variability. Fig.~\ref{fig:owens_turb_15ms} also includes the load time histories: thrust force ($F_x$), side-to-side force ($F_y$), and overturning moment (OTM). All loads remain within prescribed limits, with almost no violations due to the soft-constraint formulation in the ENMPC. {Note that the actual loads from the evaluation model (blue lines) exhibit load violations. But these violations are relatively infrequent, which illustrates controller robustness to plant-model mismatch.}

\subsubsection{Swept turbulent wind conditions $U_\infty = 5$--$25$ m/s:}

The ENMPC performance is further evaluated using turbulent wind realizations across the full operational wind speed range from cut-in to cut-out. Turbulence intensity values are prescribed in accordance with the IEC~61400-1 wind turbine design standard~\citep{iec61400_2005}; see Fig.~\ref{fig:IEC_turb}.
Fig.~\ref{fig:owens_turb_sweep} presents the min--max results of the ENMPC responses under turbulent conditions for $U_\infty = 5$--$25$~m/s, while Fig.~\ref{fig:owens_turb_sweep_IQR} shows three percentiles: the 10th percentile, the 50th percentile (median) and the 90th percentile. The inter-percentile range (IPR), defined as the 90th percentile minus the 10th percentile, quantifies the variability of the response distribution, taking into account more samples than the conventional inter-quartile range, but still removing less frequent samples. As wind speeds approach the cut-in value (5~m/s), turbulence intensities exceed 20\%, resulting in more pronounced rotor speed fluctuations. Nevertheless, the ENMPC preserves optimal energy capture and maintains rated RPM regulation at higher wind speeds, while reducing power variability.  Smaller loads are observed in the ENMPC results under turbulent conditions compared to the baseline strategy evaluated at the same mean wind speed. 

Turbulent wind simulations highlight both the strengths and limitations of the proposed torque-only ENMPC framework. The controller maximizes mean power, enforces load and speed constraints, and operates with a unified formulation—without regime switching or gain scheduling. {We conjecture that the increased constraint violations observed under turbulent inflow, compared to steady-wind cases, primarily stem from the present formulation’s assumption that, at each control update,  only instantaneous wind measurements are available to the controller and held constant over the prediction horizon.}

\section{Conclusion}
% \vspace{-.5in}
This paper presents an ENMPC framework for VAWTs that enables smooth, constraint-aware operation across the full wind speed envelope using generator-torque-only actuation. Unlike conventional controllers requiring switching logic, the proposed approach adopts a unified receding-horizon formulation over one rotor revolution, explicitly enforcing constraints on rotor speed, thrust force, lateral force, and overturning moment.
{\bf Numerical results demonstrate that the ENMPC controller achieves substantially lower power fluctuations while imposing lower structural loads despite turbulence.} Validation in the high-fidelity OWENS aero-structural simulation environment further confirms robust constraint handling through the use of soft constraints and stable operation across the full operating envelope, including the critical transition from partial-load (Region 2) to full-load (Region 3) operation.

Overall, the results demonstrate that the proposed economic nonlinear model predictive control framework provides a rigorous and practically viable solution for advanced VAWT control, enabling optimized energy capture, safe operation, and improved grid compatibility. {Future work will focus on extending the proposed ENMPC framework to account for dynamic wind direction variations under turbulent wind conditions, implementing and experimentally validating the controller on a physical VAWT test platform in a wind tunnel and extending the framework to rotors with additional actuation.}
{In addition, a more systematic approach to MPC parameter tuning will be investigated. Specifically, simulations using the nominal operating strategy can be performed to obtain the time histories of the relevant variables. The resulting maximum and minimum values can then be used to establish appropriate normalization ranges for the variables in the cost function, thereby reducing the sensitivity of the optimization to differences in variable magnitudes.}

\begin{ack}
% \vspace{-0.1in}
This research was supported by the U.S. Department of Energy’s Advanced Research Projects Agency–Energy (ARPA-E) through the ATLANTIS program under the project titled “A Low-Cost Offshore Floating Power Generation System for Energy-efficient Underwater Data Center” (No. DE-AR0001179). The opinions, findings, conclusions, and recommendations expressed in this work are those of the authors and do not necessarily reflect the views of ARPA-E. The authors appreciate the support of the ARPA-E program and its staff, as well as the project team.
\end{ack}

% \section*{DECLARATION OF GENERATIVE AI AND AI-ASSISTED TECHNOLOGIES IN THE WRITING PROCESS}
% During the preparation of this work the author(s) used [NAME TOOL / SERVICE] in order to [REASON]. After using this tool/service, the author(s) reviewed and edited the content as needed and take(s) full responsibility for the content of the publication.
\vspace{-0.1in}
\bibliography{ifacconf}             % bib file to produce the bibliography
                                                     % with bibtex (preferred)

% \appendix
% \section{A summary of Latin grammar}    % Each appendix must have a short title.
% \section{Some Latin vocabulary}              % Sections and subsections are supported  
%                                                                          % in the appendices.

\clearpage
\section{Table Headings}
Table 1. VAWT key specifications

Table 2. MPC tuning parameters

\clearpage
\section{Figure Captions}

Fig. 1. Schematic of the 5-MW VAWT

Fig. 2. Power coefficient surface generated using OLAF

Fig. 3. ENMPC control diagram including the high-fidelity plant model

Fig. 4. ENMPC responses under steady wind conditions, $U_\infty = 15$ m/s

Fig. 5. Average ($\cdot$) and Min-max range ($|$) of the closed-loop responses under different steady wind conditions,  $U_\infty = 5$--$25$~m/s

Fig. 6. Variation of turbulence intensity $T_I$ with mean wind speed $U_\infty$ (IEC)

Fig. 7. Turbulent wind $U_\infty = 15$ m/s, $T_I = 12\%$

Fig. 8. ENMPC responses under turbulent wind conditions, $U_\infty = 15$ m/s and $T_i = 12\%$

Fig. 9. Average ($\cdot$) and min-max range ($|$) of the closed-loop responses under the turbulent wind conditions from Fig. 6 for $U_\infty = 5$--$25$~m/s, compared to the baseline operating strategy under the same conditions

Fig. 10. Median ($\cdot$), and 10th to 90th percentile range ($|$) of the closed-loop responses under the turbulent wind conditions from Fig. 6 for $U_\infty = 5$--$25$~m/s, compared to the baseline operating strategy under the same conditions

\end{document}